\documentclass[manuscript, nonacm]{acmart}
\usepackage{enumitem}
\usepackage{multirow}
\AtBeginDocument{%
  }

\setcopyright{acmlicensed}
\copyrightyear{2026}
\acmYear{2026}
\acmDOI{XXXXXXX.XXXXXXX}
\acmConference[Conference acronym 'XX]{Make sure to enter the correct
  conference title from your rights confirmation email}{June 03--05,
  2018}{Woodstock, NY}
\acmISBN{978-1-4503-XXXX-X/2018/06}

\begin{document}

\title[Decide Whether to Scan, Not Which Rules]{Decide Whether to Scan, Not Which Rules: A Cost Study of Selective Static Security Analysis and LLM Selectors in CI}

\author{Mehzabin Sadat Aothoi}
\correspondingauthor
\authornote{Both authors contributed equally to this research.}
\email{mehzabin.sadat.aothoi@g.bracu.ac.bd}
\orcid{0009-0000-4725-1040}
\author{Samin Ahsan}
\authornotemark[1]
\email{samin.ahsan@g.bracu.ac.bd}
\orcid{0009-0007-0511-4612}
\affiliation{%
  \institution{Independent Researchers}
  \city{Dhaka}
  \country{Bangladesh}
}

\author{Muhammad Iqbal Hossain}
\affiliation{%
  \institution{Department of Computer Science and Engineering, BRAC University}
  \city{Dhaka}
  \country{Bangladesh}}
\email{iqbal.hossain@bracu.ac.bd}
\orcid{0000-0002-0915-9291}


\begin{abstract}
Static application security testing (SAST) tools are typically integrated into continuous integration (CI) pipelines and run all rules on every commit. Limiting execution to rules relevant to a specific change can save time; however, the cost of selecting the rules and the cost of what a skipped rule would have caught are rarely evaluated together. We measured both in an initial study of 249 security checks (139 Semgrep rules and 110 CodeQL queries) across 1,087 snapshots of 111 Java projects on CI-sized hardware. The median duration for a full scan was 1.8 minutes per commit, with 47.5\% of that time representing a fixed cost that rule selection cannot eliminate. An ideal, cost-free selector that runs only the rules that generate warnings on changed files would reduce scan time by 49.7\% through rule selection, but by 87.1\% by deciding whether to run each tool at all. We benchmarked four commercial large language models (LLMs), open models, a keyword rule, and a fine-tuned 0.5B model, accounting for each selector's time and cost. When LLMs selected individual rules, they missed far more scanner warnings than when the same outputs were used only to enable or disable entire tools (Claude Opus: 205 versus 125 of 350 commits with warnings). Moving the model out of the commit path costs little: a decision generated by Opus once per group of projects, implemented as a small program or scan policy, missed the warnings of 66 to 92 of these 350 commits and saved 74 to 101 seconds per commit, with no model call at commit time. Selection pays off when it decides whether to scan, not which rules to execute.
\end{abstract}



\maketitle

\section{Introduction}
Static Analysis Security Testing (SAST) generally runs on commits with a multitude of rules enabled in Continuous Integration (CI) to catch security flaws as early as possible in the software lifecycle. The developer expectation is that CI builds will finish in around 10 minutes~\cite{hilton10.1145, martinfowlerCI}, and any slower analyses tend to be generally ignored or abandoned~\cite{Sadowski7194609}. Charoenwet et al.~\cite{charoenwet2024} report an average SAST run time of 20 seconds to 45 minutes per commit for C/C++ tools. Every second spent on rules that add nothing is wasted computing and waiting time, repeated on every commit of every project even if an analysis in fact fits the budget. 

A natural solution for this could be \emph{selective analysis}, which only runs the rules that are relevant for the change at hand. Test selection based on file dependencies~\cite{Gligoric10.1145}, test failure history~\cite{Elbaum10.1145}, or learned models~\cite{machalica2019} saves a large share of testing effort, and recent work has explored Large Language Models (LLMs) to reason about code and vulnerabilities~\cite{Yang_2025, li2025}. However, two costs are usually disregarded when such approaches are applied to SAST: (1) the selector's own cost, since an LLM can take seconds per commit, and (2) the cost of what a skipped rule would have caught. The savings are also bounded, as initialization processes such as parsing, building a database, and resolving dependencies are part of every scan and cannot be skipped even by choosing rules. Prior studies on measuring per-commit selection of SAST rules or tools with these costs counted are limited to our knowledge. The closest work is file selection for scanning based on code churn~\cite{Hazimah2026}.

Our work reports a study of when selective rule execution pays off considering all costs. We conduct this research with the following research questions:

\begin{itemize}
    \item \textbf{RQ1:} How is SAST time split between fixed cost and per-rule cost, and how much could a perfect, zero-overhead rule selector save? 
    \item \textbf{RQ2:} Do LLM, small-model, and keyword selectors save more than they cost, once their own latency, API spend, and missed warnings are counted?
    \item \textbf{RQ3:} Can a decision program that an LLM writes once, or an offline per-project profile, keep these savings without a model call on each commit?
\end{itemize}

We find that selection pays off when it decides whether to scan, economically, not when it decides which rules to run. Our contributions through this work can be summarized as follows:
\begin{itemize}
    \item A rule-level cost profile of two widely used SAST tools, Semgrep and CodeQL, on real Java projects that separates fixed from per-rule cost and predicts the cost of any rule subset within 5.2\%.
    \item The ceiling of rule selection: choosing rules can save at most about half of a scan, while deciding whether to run each tool can save most of it.
    \item A benchmark of selectors that counts their own time and money: 4 commercial LLMs, open models on a CI-sized CPU, a fine-tuned 0.5B model and a keyword rule, all on identical commits.
    \item ``Compile, don’t call'' for CI scan selection: a decision program written once by an LLM, as a program or as a scan policy for a fixed engine, keeps the savings of per-commit calls with no model in the commit path.
\end{itemize}

\section{Related Work}
\label{sec:related-work}
\subsection{Static Analysis in CI and Change-Based Selection}
Experience from the industry shows that code analysis results must be quick and actionable to be usable~\cite{Sadowski7194609, Sadowski10.1145/3188720}. Developers may refrain from using static analysis because of false positives and the presentation of warnings~\cite{Johnson6606613}. In one instance at Facebook, the same analysis had far more impact when it ran at \verb|diff| time on the change under review~\cite{Distefano10.1145}. CI studies identify long builds as common~\cite{Ghaleb2019} and build time is a key trade-off against assurance~\cite{hilton10.1145}. To reduce time, tools now narrow scans to newly made changes. Diff-aware scans from Semgrep report only findings introduced by a change~\cite{semgrepSemgrepSemgrep}, and CodeQL's incremental pull request analysis checks only new or changed code, up to 20\% faster~\cite{githubIncrementalSecurity}, later with a cached database of the whole code base~\cite{githubFasterIncremental}. These strategies reduce the fixed part of a scan, while rule selection, acting as a complement, targets the per-rule part. Closest to our work, Selective-SAST scans the files code-churn indicators mark as risky and reports a median saved time of 15.21\% against full Semgrep scans on Jamstack repositories, with security retention evaluated on 17 findings~\cite{Hazimah2026}. While this approach selects files, we select rules and tools, and charge each selector for its own cost and misses. Test selection saves testing effort by running a subset of tests~\cite{Gligoric10.1145, machalica2019}, and RAISE predicts if additional fuzzing is needed for each project and day~\cite{kato2026raise}. Instead, we select scanner rules and tools per commit and weigh their cost against what they would miss.

\subsection{SAST Effectiveness vs. Direct LLM Scanning}
Li et al.~\cite{Kaixuan10.1145} looked at Java SAST tools on both benchmark and real-world vulnerabilities. Charoenwet et al.~\cite{charoenwet2024} looked at SAST tools on vulnerability-contributing commits, the setting a code reviewer sees. At the repository level, the SAST tools find very few vulnerabilities with very few false positives, whereas the LLMs find many more but with a high number of false positives~\cite{zhou2024}. A benchmark of three SAST tools and three LLMs on 10 C\# projects found that the LLMs had higher F1 scores but also more false positives and less precise locations~\cite{Gnieciak11261665}. Over a decade of C/C++ code, the newer CodeQL releases do better, primarily because they are more alerting. Most Semgrep runs have parser or timeout issues even though they report success~\cite{tang2026}. Vulnerabilities that are assembled over several commits are largely invisible to per-commit analysis~\cite{majumdar2026}. Running an LLM directly on the whole repository is also expensive: one study took over 44 hours to run on a single 395-file Java repository~\cite{irsan2026}. The upshot is that you are better off using LLMs in conjunction with scanners rather than replacing scanners with LLMs.

\subsection{Offline LLM-Written Checkers}
LLMs have been used to synthesize checkers~\cite{Yang_2025, liu2025} and to infer taint specifications for CodeQL~\cite{li2025}. LLM-generated CodeQL queries detected 50 instead of 19 of 112 vulnerabilities in one study, for less than \$13~\cite{irsan2026}. A program found by an LLM-driven search can then run cheaply, without the LLM~\cite{RomeraParedes2023}, and LLM-written labeling programs can replace per-item LLM calls at a fraction of the cost~\cite{huang2025, huang2025alchemist}. More generally, ``compiled AI'' lets an LLM generate deterministic code once, which then runs with few or no model calls, for workflow automation~\cite{trooskens2026}, database operators~\cite{dong2026} and program synthesis~\cite{naik2026}. Whereas these systems compile LLMs into detectors or tasks, we compile the decision of which scanners to run.

\subsection{Post-Scan LLMs}
A complementary line uses post-scan LLMs for false-positive filtering in industry~\cite{du2026}. ZeroFalse takes the CodeQL alerts and enriches them with flow and CWE-specific context prior to the LLM making a judgment on them, achieving an F1 of 0.912 on the OWASP Java Benchmark~\cite{iranmanesh2025}. Our selectors act prior to the scan: they decide whether the tool even runs, which also avoids the fixed cost of running it. The two can be combined, with triage being applied to the scans that do run.

\section{Methods}
\subsection{Tools and Rules}
We incorporated two widely used SAST tools for our study: Semgrep and CodeQL. Semgrep (v1.183.0) works by matching code against syntactic patterns, and CodeQL (v2.27.4) works by first converting the program into a database and then running queries over it so it can follow data flow across functions. The Semgrep engine is open source~\cite{semgrepdev}, and its registry rules can be used. CodeQL is free for research on open-source code and can be used to analyze Java without having to build the project~\cite{githubCodeQLBuildOptions}.

We have retained only the security checks: 139 Java rules from the security category of the Semgrep registry and 110 security queries from CodeQL's security extended suite~\cite{githubCodeQLQuerySuites, githubCodeQLJavaKotlinQueries}. Table~\ref{tab:securityPool} details this pool of 249 rules. The two toolsets are very complementary; a little over half of the CodeQL queries (57.3\%) focus on data flow across the application, compared to 15.1\% of the Semgrep rules. Together they cover 100 different weakness types (CWEs), including 11 of the 19 entries in the 2025 CWE Top 25~\cite{mitreCWETop25_2025} that are relevant to Java.

\begin{table}[!h]
\caption{The security rule pool}
\label{tab:securityPool}
    \begin{tabular*}{\textwidth}{@{\extracolsep{\fill}}llll@{}}
    \toprule
                            & \textbf{Semgrep}     & \textbf{CodeQL}      & \textbf{Both}            \\
                            \midrule
\textbf{Rules}                       & 139         & 110         & 249             \\
\textbf{Data-Flow Checks}            & 21 (15.1\%) & 63 (57.3\%) & 84 (33.7\%)     \\
\textbf{Highest-Severity Level}      & 31 (22.3\%) & 63 (57.3\%) & 94 (37.8\%)     \\
\textbf{High or Very-High Precision} & 36 (25.9\%) & 67 (60.9\%) & 103 (41.4\%)    \\
\textbf{Distinct CWEs}               & 44          & 88          & 100 (32 shared) \\
\textbf{Java CWE Top 25 (of 19)}     & 10          & 10          & 11              \\
\bottomrule
    \end{tabular*}
\end{table}

\subsection{Dataset}
We collected data from the Maven advisories as reviewed in the GitHub Advisory Database. Of the 3,396 advisories that linked to a fix commit on GitHub, 2,497 (73.5\%) had at least one CWE that was targeted by at least one rule in our pool. We restricted our attention to projects with at least three such advisories (mostly Java, $\ge$60\% of source files) and between 100 and 15,000 Java files, leaving us with 125 projects and 1,317 advisories. For each fix, we went back via SZZ \cite{Jacek10.1145} to the commits that last touched the changed lines and applied the standard filters~\cite{Sunghun4019564, Costa7588121, Iannone9672730}; as per Meneely et al.~\cite{Meneely6681339}, we refer to these as the vulnerability-contributing commits. This gave us 599 vulnerabilities in 111 projects with 2,535 vulnerability-commit pairs (1,993 distinct commits). 49.7\% of the vulnerabilities were rated high or critical. A function that is changed by both the contributing commit and the fix is a vulnerable function~\cite{charoenwet2024}.

To look at realistic commit sequences we slid a 100 commit window over the history of each project and kept the 20 projects whose windows had the most vulnerabilities. These CI streams had between 57k and 1.2M lines of Java (median 215k) and 3,682 commits of which 646 changed the dependency declarations.

\subsection{Measuring Scan Cost}
We call one run of both tools on a single commit a scan. Each scan examined the entire project at that commit, with both tools in their default settings, as expected in a CI pipeline. Each scan was run on 4 logical CPUs (two of the performance cores on an i7-12700, pinned with taskset) with up to 14 GB of memory, similar to a standard GitHub-hosted Linux runner for a public repo (4 CPUs, 16 GB)~\cite{githubHostedRunners}. At any one time, we had at most 2 scans running (each on its own cores). When we ran the 15 scans individually and in pairs, we found that running in pairs slowed each scan by only 2.4\% (median). CodeQL maintained a dependency cache per project, which we pre-populated with a warm-up run that was not time-constrained, as advised when timing JVM-based tools \cite{Georges10.1145, Kalibera10.1145}.

We scanned 1,087 commits in total. From the 15 highest-ranked streams, we scanned every second commit as well as the vulnerability-contributing commits in them (total 778 commits), and we weighted the results to account for the fact that we were only scanning every second commit. We also scanned 309 further vulnerability-contributing commits (one per vulnerability and at most five per project). The total scan time was 49.8 hours of machine time. The timing results exclude 180 scans whose time included network downloads or whose logs were not fully readable, but warnings from those scans were still used.

\subsubsection{\textbf{Fixed vs Per-Rule Cost}}
For Semgrep, the cost of a rule was the time it took to match. Semgrep reports this for each rule when run with the \texttt{-{}-time} option. The fixed cost was the time taken to start up, load the rules, and parse the code. For CodeQL, the fixed cost was the time taken to build the database plus the engine overhead, which is everything other than the actual query evaluation. During query evaluation, CodeQL can generate an evaluator log which will show you every computation that was performed, how long it took, and which queries used it. We charged a computation used by a single query to that query and split any work shared between multiple queries (e.g., the data flow library) equally between them. Each rule also has a small cost outside of its own work, as the tool has to load it and report the results. We estimated this from runs on random subsets of rules (25\%, 50\% and 75\% of the rules on six snapshots). With those pieces, we could then predict the cost of any subset of rules. On held-out snapshots, the mean absolute error was 5.2\% for CodeQL and 4.2\% for Semgrep.

\subsubsection{\textbf{Total cost}}
The total cost of a selection strategy S on commit C is the selector's own time plus the fixed cost plus the cost of the selected rules, with a penalty for every vulnerability that a skipped rule would have caught:

\begin{equation}
\mathit{TotalCost}(S, C) =
  T_{\mathit{selection}}(S)
  + T_{\mathit{fixed}}(C)
  + \sum_{r \in R_S(C)} T_{\mathit{rule}}(r, C)
  + \sum_{d \in D_{\mathit{missed}}(S, C)} P(d)
\label{eq:total}
\end{equation}

where $S$ is the selection strategy and $C$ the commit;
$T_{\mathit{selection}}(S)$ is the selector's own time;
$T_{\mathit{fixed}}(C)$ is the fixed cost of the scan (start-up, parsing and,
for CodeQL, building the database);
$R_S(C)$ is the set of rules that $S$ chooses to run on $C$, and
$T_{\mathit{rule}}(r, C)$ is the cost of rule $r$;
$D_{\mathit{missed}}(S, C)$ is the set of vulnerabilities that the full rule set
would detect on $C$ but the chosen rules miss; and
$P(d)$ is the developer effort spent on a missed vulnerability $d$.

To choose values for $P$, we looked at industrial data: fixing a defect took 0.16-0.32 hours during coding and up to 4.35 hours when it was found in system test or after release~\cite{nichols2020costbenefitsstaticanalysis}. Whether late fixes really cost much more is debated~\cite{Menzies_2016}, and a security vulnerability that reaches a release also needs an advisory and a patch. We therefore used $P$ = 0.5, 4 and 40 hours, the last standing for a serious security incident. We also report the break-even penalty, the value of $P$ above which selection loses time overall.

\subsubsection{\textbf{What a scan finds}}
A rule warns on a commit if it reports a warning in a file the commit changes. On the snapshot of a vulnerability-contributing commit, a rule detects the vulnerability if it warns inside a vulnerable function. We computed 95\% confidence intervals by resampling whole projects 2,000 times, because commits of one project are not independent \cite{efron1994bootstrap, Field2007}.

\subsection{Selectors Called on Every Commit}
All selectors received identical input for each commit: the git diff of Java and build files. Each selector determined which rules to execute, and any tool without a selected rule was omitted.

\subsubsection{\textbf{Baselines}}
The evaluation included comparisons with several approaches: executing all rules, which is the current standard practice, and omitting all scans. Employing a perfect oracle that selects only the rules which generate warnings or detections, and utilizing a keyword-based rule that triggers both tools exclusively when an added line invokes a security-sensitive Java API, such as SQL, commands, XML, deserialization, cryptography, web input, files, reflection, or secrets.

\subsubsection{\textbf{Commercial LLMs}}
Claude Opus, Sonnet, and Haiku 5.5 were evaluated using Claude Code, while Gemini 3.1 Pro (preview) was assessed via Gemini CLI. Each model was tested on the same set of 1,000 commits, comprising every commit associated with a vulnerability and a random sample of other commits. Each invocation received a brief instruction, the 249 rules, including tool, identifier, CWE, and name, and the git diff. The model responded with the rules to execute. Each response was evaluated twice: once as provided, and once at the tool level, where a tool was considered executed if any of its rules was selected. The selector's processing time was measured as the wall time of the call.

\subsubsection{\textbf{Open models without training}}
Qwen2.5-Coder-1.5B-Instruct \cite{hui2024qwen25} was provided with the same prompt on the same commits, while DeepSeek-R1-Distill-Qwen-1.5B \cite{Guo_2025} was evaluated on 60 commits. Since CI runners lack GPU resources, processing time was measured on a CI-sized CPU (four threads). Any unreadable response was treated as ``run all rules.''

\subsubsection{\textbf{Risk dial (fine-tuned open model)}}
Qwen2.5-Coder was fine-tuned in two sizes (0.5B and 1.5B parameters) using LoRA~\cite{hu2021loralowrankadaptationlarge} to predict which scanners would report findings on a code change. Training and testing employed a five-fold split by project, ensuring that each prediction was made for a project not encountered during training. The prediction alone does not determine whether to perform a scan; this decision also depends on the cost associated with missing a vulnerability. Let $p_t$ denote the predicted probability that tool $t$ reports a finding, $w_t$ the probability that such a report corresponds to a vulnerability detected by the full rule set, $c_t$ the typical running time of the tool in the project, and $P$ the penalty for a missed vulnerability, as defined in Eq.~(\ref{eq:total}). Tool $t$ was executed if:

\begin{equation}
p_t \, w_t \, P \;\geq\; c_t ,
\label{eq:dial}
\end{equation}

Both sides of the equation are expressed in units of time. The left side quantifies the expected cost of skipping the tool, calculated as the probability that it would have detected a vulnerability multiplied by the cost of missing that vulnerability. The right side quantifies the cost of running the tool. The value of $p_t$ was adjusted to account for oversampling of positive examples during training~\cite{Saerens6789744}.

This selector is referred to as the \emph{risk dial}, as $P$ functions analogously to a dial that determines the level of risk a team is willing to accept in exchange for reduced scanning time. When set to a low value (low $P$), missing a vulnerability incurs a low penalty, resulting in most scans being skipped and maximum time savings. Conversely, a high value (high $P$) leads to more scans and fewer missed vulnerabilities. At the extremes, the selector either always skips or always performs scans. A single trained model thus provides a family of selectors, allowing each team to choose its preferred risk setting.

\subsubsection{\textbf{Scoring.}} For a selector $S$, the \emph{net time saved} is the
full-scan time minus the time of the scan it chooses and its own time,
averaged over the ordinary stream commits:
\begin{equation}
\mathit{Saved}(S) = \frac{\sum_{C} \omega_C \left( T_{\mathit{full}}(C)
  - T_{\mathit{scan}}(R_S(C), C) - T_{\mathit{selection}}(S, C) \right)}
  {\sum_{C} \omega_C} ,
\label{eq:saved}
\end{equation}
where $T_{\mathit{full}}(C)$ is the time of a scan with all rules,
$T_{\mathit{scan}}(R_S(C), C)$ is the time of the rules $S$ runs on $C$ plus the
fixed cost of each tool that runs (a skipped tool costs nothing), and the weight
$\omega_C$ corrects for scanning only every second stream commit.

Of the 1,000 commits, 350 had warnings in their changed files; a selector
\emph{misses} such a commit if it runs none of the rules that warn. Separately,
44 commits contained a vulnerability that the full rule set detected; a selector
misses it if it runs none of the detecting rules. We report 95\% Wilson
intervals~\cite{afed75f6} for miss rates.

\subsection{\textbf{Deciding Before the Commit}}
\subsubsection{\textbf{Decision programs by Opus.}}
For each of the 5 project folds, we called Claude Opus 5.5 once with the 249 rules and about 140 examples from the other folds. We had 45 commits where a scanner reported something, and 60 where it did not. Opus produced a decision program, one Python function that takes a commit's diff and outputs whether to run Semgrep and CodeQL. We then ran that decision program on the commits in its own, separate fold. Before we ran it, we checked that it only used regular expressions and no files, no network, no dynamic code at all. A crash would have meant ``run both''. As LLM output is inherently variable, we did this process three times with fresh examples.

\subsubsection{\textbf{Scan Policies.}} 
The generated program would have to be inspected before it ran and could still have failed. We therefore also asked Opus with the same rules and examples to provide a scan policy. For each tool, this would be regular expressions for changed lines and changed file paths, and two size limits above which both tools would run. A fixed decision engine would apply the policy to each commit and reject any patterns that were invalid or would make matching too slow.

\subsubsection{\textbf{Decision Programs by Qwen.}}
An organization that would not send its code out would need a model it could run itself, so we did the same with Qwen3.8-27B \cite{qwen38}. On the free cloud GPUs we had access to, two NVIDIA T4s, 16GB each, it only fit in 4-bit precision. It got the same prompts as Opus, its reasoning mode was off to keep each answer within the GPU session limit, answers were capped at 8,192 tokens and temperature/top-p/top-k were set to the values recommended in its model card (without the card’s presence penalty). An attempt that produced no usable program or policy at all was still counted as a ``run both tools'' for that fold.

\subsubsection{\textbf{Offline Profiles.}}
We replayed each stream in time order. For each
project and tool, a profile recorded how often the tool reported something over
the last 10 fully scanned commits, and we used this rate as $p_t$ in
Eq.~(\ref{eq:dial}). We compared four rules for refreshing a profile with a new
full scan: never, every 20 commits, whenever a dependency declaration changed,
or on either of these two triggers. Each refresh is a full scan, so we counted
its time as cost.

\section{Results}
\subsection{Fixed Cost Dominates, and Bounds Rule Selection}
\begin{figure}[!ht]
  \centering
 \includegraphics[width=0.6\linewidth]{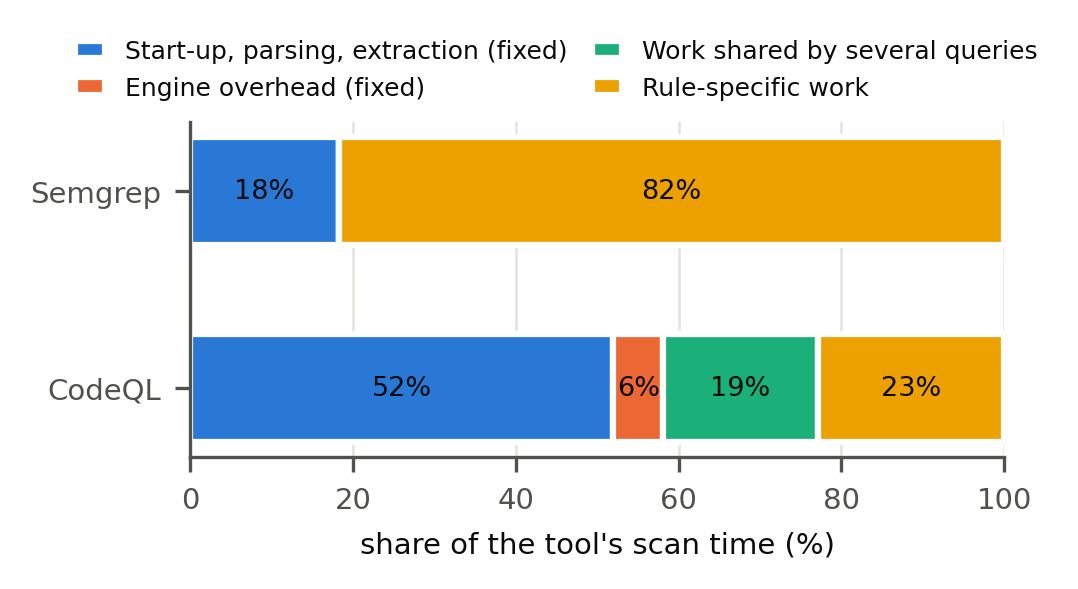}
  \caption{Tool scan time distribution on the timed stream commits}
  \label{fig:tool-scan-time}
  \Description{A horizontal bar chart showing the portions of time Semgrep and CodeQL take during scanning.}
\end{figure}

On the 711 timed stream commits, a full scan took a median of 1.8 minutes (95\% CI 1.2–3.2; 90th percentile 6.5 minutes, maximum 8.0), so every commit fit a 10-minute budget. Of all scanning time, 47.5\% was fixed (95\% CI 43.4–51.0\%): 18.2\% of Semgrep’s time and 58.1\% of CodeQL’s as shown in Figure~\ref{fig:tool-scan-time}. CodeQL’s time split into database creation (52.0\%), fixed engine overhead (6.1\%), per-query loading and reporting (5.2\%), work shared by several queries (19.1\%) and query-specific work (17.6\%).

\begin{figure}[!ht]
  \centering
 \includegraphics[width=0.6\linewidth]{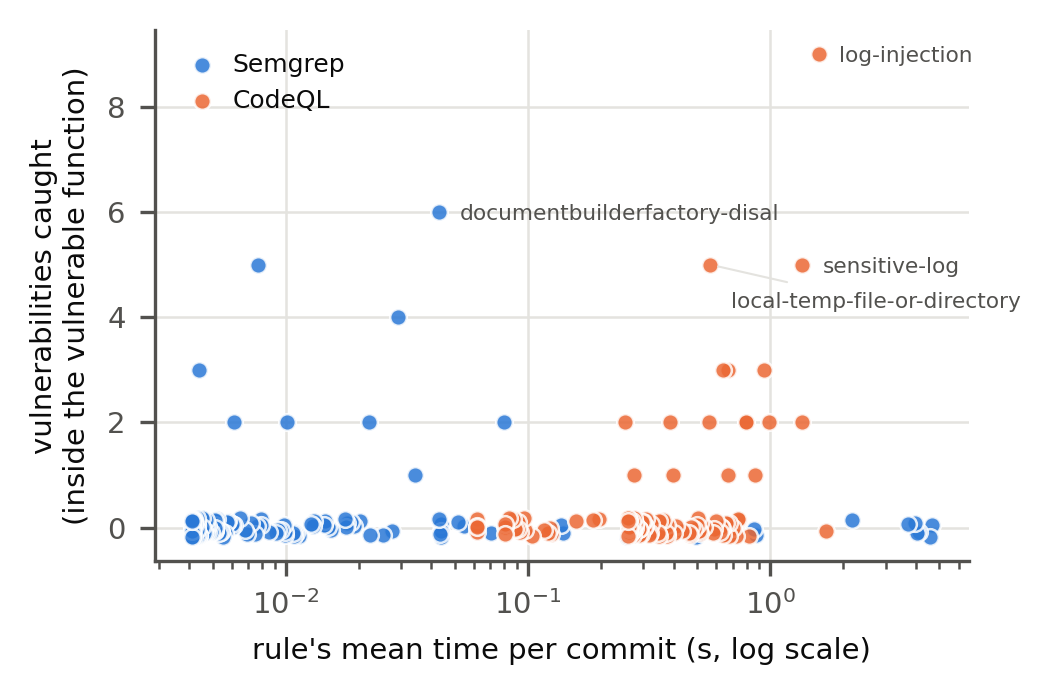}
  \caption{Each rule’s mean time per commit against the vulnerabilities it detected inside a vulnerable function. Most rule time goes to rules that detected none.}
  \label{fig:rule-mean-time}
  \Description{}
\end{figure}

In Semgrep, the costliest 10\% of rules took 94.4\% of the rule time, and the five costliest were all taint rules. In the case of CodeQL, the costliest 10\% took 26.3\%. Few rules find anything: only 26 of the 249 rules detected any of the 398 scored vulnerabilities, and 99.3\% of Semgrep’s rule time and 71.2\% of CodeQL’s went to rules that detected none, as shown in Figure~\ref{fig:rule-mean-time}. Either tool detected 13.1\% of the vulnerabilities (95\% CI 8.9–17.8\%) inside a vulnerable function, and 33.2\% at file level. A rule’s cost also varied little between commits of the same project. The median coefficient of variation was 0.04 for CodeQL queries and 0.17 for Semgrep rules that take at least 10 ms, which makes per-project profiles possible.

Since a tool's fixed cost is incurred with each execution, an ideal zero-overhead selector that executes only the rules issuing warnings on modified files would reduce scan time by 49.7\%, with a 95\% confidence interval of 46.8\% to 53.5\%. If the selector is capable of omitting entire tools, the savings increase to 87.1\%, with an interval of 83.9\% to 90.3\%, as the median commit required none of the 249 rules. When evaluated by detected vulnerabilities rather than warnings, the two upper bounds become 52.5\% and 99.7\%. Thus, the primary advantage of selection arises from the ability to skip entire tools.

Retaining only the rules responsible for 20\% of the rule execution time, as ranked on other projects, resulted in a savings of 46.5 seconds per commit but failed to detect 23.1\% of vulnerabilities. Given that scanners identify few vulnerabilities and such vulnerabilities are infrequent, this approach would only be inefficient if the cost of a missed vulnerability exceeded 59.5 developer-hours, with a 95\% confidence interval of 22.8 to 271.5 hours. For various subset sizes, the break-even point ranged from 23 to 60 hours. Even the lowest value in this range significantly exceeds the maximum time required for late defect fixes in industry, which was at most 4.35 hours \cite{nichols2020costbenefitsstaticanalysis}.

\subsection{LLMs Fail at Rule Selection but Succeed at Tool Gating}
\begin{figure}[!ht]
  \centering
 \includegraphics[width=1\linewidth]{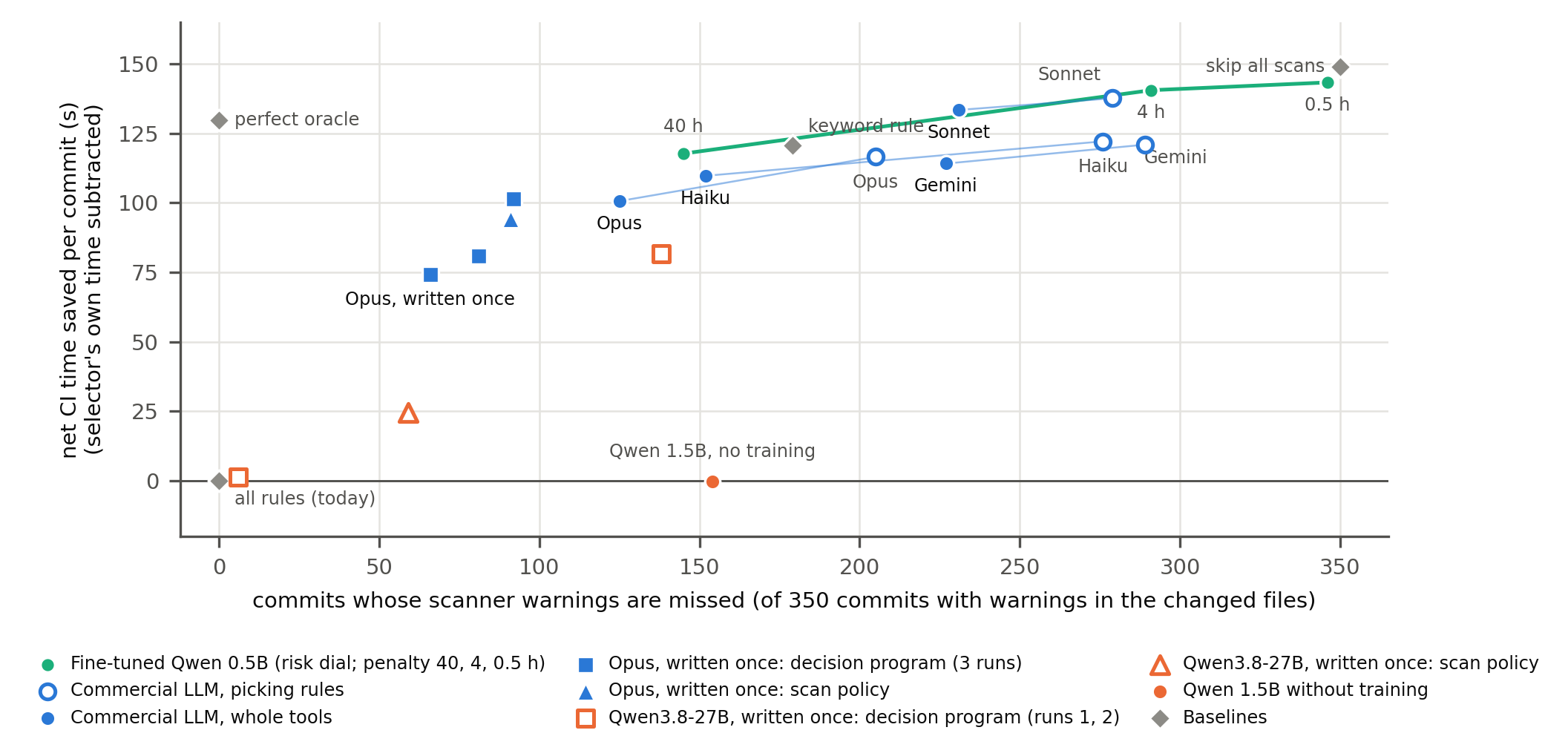}
  \caption{Commits whose scanner warnings are missed against net CI time saved per commit}
  \label{fig:warning-missed}
  \Description{}
\end{figure}

Table~\ref{tab:selector-compare} lists all selectors evaluated on the same set of 1,000 commits. Figure~\ref{fig:warning-missed} plots these results as a trade-off, with each point representing a selector. The further left a point is, the fewer warnings it misses, and the higher up the point, the greater the CI time savings, taking into account the cost of the decisions. The ideal point is in the top-left corner. For comparison, skipping all scans saves 148.9 seconds per commit but misses all warnings. A perfect oracle, which runs only the rules that are actually needed, saves 129.7 seconds and misses no warnings.

\begin{table}
\centering
\footnotesize
\caption{Selectors on the same 1,000 commits. Net saved is the average CI time
saved per commit compared with scanning everything, after the selector's own
time; the brackets give the 95\% confidence interval, so 116.5\,s [108.2, 125.2]
means an average saving of 116.5\,s, most likely between 108.2 and 125.2\,s.
Missed warnings are out of 350 commits, missed vulnerabilities out of 44.
``Rules'': only the chosen rules run; ``tools'': a tool runs if any of its rules
was chosen.}
\label{tab:selector-compare}
    \begin{tabular*}{\textwidth}{@{} p{0.22 \textwidth} p{0.10\textwidth} p{0.20\textwidth} p{0.10\textwidth} p{0.10\textwidth} p{0.15\textwidth}@{}}
    \toprule
    \textbf{Selector} & \textbf{Own time} & \textbf{Net saved per commit} & \textbf{Missed warnings} & \textbf{Missed vulnerabilities} & \$ \textbf{per 1,000 commits} \\
    \midrule
    All rules & 0\,s & 0\,s & 0 & 0 & -- \\
    Skip all & 0\,s & 148.9\,s [140.9, 157.4] & 350 & 44 & -- \\
    Perfect oracle & 0\,s & 129.7\,s [121.9, 138.3] & 0 & 0 & -- \\
    Keyword rule & 0\,s & 120.7\,s [112.3, 129.2] & 179 & 12 & -- \\
    \midrule
    Claude Opus 5.5, rules & 5.5\,s & 116.5\,s [108.2, 125.2] & 205 & 14 & 35.88 \\
    Claude Opus 5.5, tools & 5.5\,s & 100.6\,s [91.1, 110.1] & 125 & 6 & 35.88 \\
    Claude Sonnet 5.5, rules & 4.2\,s & 137.6\,s [129.2, 146.9] & 279 & 23 & 16.78 \\
    Claude Sonnet 5.5, tools & 4.2\,s & 133.4\,s [124.6, 142.7] & 231 & 10 & 16.78 \\
    Claude Haiku 5.5, rules & 5.5\,s & 122.1\,s [113.3, 131.2] & 276 & 26 & 1.05 \\
    Claude Haiku 5.5, tools & 5.5\,s & 109.7\,s [100.6, 119.1] & 152 & 6 & 1.05 \\
    Gemini 3.1 Pro, rules & 16.2\,s & 120.9\,s [112.1, 130.3] & 289 & 27 & free tier \\
    Gemini 3.1 Pro, tools & 16.2\,s & 114.1\,s [104.7, 123.8] & 227 & 10 & free tier \\
    \midrule
    Qwen2.5-Coder 1.5B, no training & 67.4\,s & $-0.3$\,s [$-11.7$, 10.6] & 154 & 16 & 0, CPU \\
    Risk dial 0.5B, $P$ = 4\,h & 8.1\,s & 140.5\,s [132.1, 149.1] & 291 & 34 & 0, CPU \\
    Risk dial 0.5B, $P$ = 40\,h & 8.1\,s & 117.7\,s [108.7, 126.7] & 145 & 11 & 0, CPU \\
    Risk dial 1.5B, $P$ = 40\,h & 14.9\,s & 115.1\,s [106.5, 124.3] & 174 & 15 & 0, CPU \\
    \midrule
    Opus decision program, run 1 & $<$0.1\,s & 74.3\,s [66.5, 82.6] & 66 & 4 & 3.59 once \\
    Opus decision program, run 2 & $<$0.1\,s & 101.4\,s [92.7, 110.4] & 92 & 7 & 3.59 once \\
    Opus decision program, run 3 & $<$0.1\,s & 80.8\,s [73.2, 89.5] & 81 & 3 & 3.59 once \\
    Opus scan policy & $<$0.1\,s & 94.3\,s [86.2, 102.9] & 91 & 7 & 8.93 once \\
    Qwen3.8-27B decision program, run 2 & $<$0.1\,s & 81.6\,s [73.9, 89.9] & 138 & 12 & 0, free GPU \\
    Qwen3.8-27B scan policy & $<$0.1\,s & 24.5\,s [22.7, 26.5] & 59 & 7 & 0, free GPU \\
    \bottomrule
    \end{tabular*}
\end{table}

The four commercial LLMs responded in a median time ranging from 4.2 to 16.2 seconds per commit and incurred costs between \$1.05 for Haiku and \$35.88 for Opus per 1,000 commits. These operational costs were minimal compared to the time savings achieved: each model saved between 100 and 138 seconds per commit after accounting for its own processing time. However, accuracy at the level of individual rules remained a challenge. When tasked with selecting rules, Opus missed warnings in 205 of the 350 commits containing warnings, Sonnet in 279, Haiku in 276, and Gemini in 289. When the same outputs were used solely to toggle entire tools on or off, the number of missed warnings decreased to 125, 231, 152, and 227, respectively, while the models continued to save between 101 and 133 seconds per commit. The detection of vulnerabilities exhibited a similar trend: the LLMs missed between 14 and 27 out of 44 vulnerabilities when selecting rules, but only 6 to 10 when making decisions at the tool level. In Figure~\ref{fig:warning-missed} , this improvement is represented by the transition from each hollow circle to the corresponding filled circle for each model. The LLMs are capable of determining whether a change affects security-relevant code, but not which of the 249 rules will be triggered. Increased cost resulted in only marginal improvements in accuracy: Haiku missed as few vulnerabilities as Opus, with 6 each, at one thirty-fourth of the price, but missed more warnings, 152 compared to 125.

Small open models operating on a CPU were not cost-effective. The untrained Qwen 1.5B required 67 seconds per commit, provided no net time savings, and produced unusable answers in half of the cases. DeepSeek-R1, which engages in extended reasoning prior to responding, required 167 seconds and resulted in a net loss of 156 seconds per commit.

Fine-tuning altered these results. On previously unseen projects, the 0.5B model ranked changes by the likelihood that a scanner would report an issue, achieving an AUC of 0.716 compared to 0.688 for the 1.5B model, and operated more quickly on the CPU, requiring 8.1 seconds versus 14.9 seconds. The model's decisions corresponded to the penalty parameter, which is depicted as a curve in Figure~\ref{fig:warning-missed}. At a penalty of 40 hours, the model saved 117.7 seconds per commit and missed 145 commits with warnings and 11 vulnerabilities, closely matching the keyword rule, which saved 120.7 seconds and missed 179 warnings and 12 vulnerabilities. At lower penalty values, the model skipped more scans, as the cost of scanning exceeded the expected benefit.

\subsection{Deciding Before the Commit}
All 15 Opus decision programs passed the safety check and executed without errors in no more than 26 ms per commit. Each program consisted of 130–220 lines, including lists of security-sensitive Java APIs per tool, special cases for build and configuration files, and a rule mandating that large changes are always scanned. The average cost of 5 programs was \$3.59, with a writing time of 1–5 minutes. The decision programs missed warnings on 66–92 of the 350 commits, which is fewer than the 125 warnings flagged by Opus on every commit, and saved 74–101s per commit compared to the baseline of 100.6s. They missed 3–7 of the 44 detected vulnerabilities, compared to 6 missed by Opus per commit. Once written, Opus achieved the same trade-off region as per-commit calls for a single payment of a few dollars and with no latency at commit time.

Opus’s five policies enumerated 59–117 code patterns per tool and established size limits of 200–300 changed lines and 6–10 changed files. The engine made decisions in under 1ms per commit (median). The policies missed warnings on 91 commits and 7 vulnerabilities, saving 94.3s per commit, which is comparable to the decision programs. The cost to write these policies was \$8.93. A practical advantage of this approach is that nothing generated by the model is executed; instead, a reviewer examines a list of patterns rather than a program.

Within the imposed resource constraints, Qwen3.8-27B demonstrated significantly lower reliability. Of its 13 program attempts, 4 were terminated due to token limits and 2 crashed on nearly every commit, resulting in only 7 successful runs. Only the second run produced a functional program for every fold, saving 81.6 s per commit but missing the warnings in 138 commits and 12 vulnerabilities, which is similar to the keyword rule but with less time saved. None of its five policies was complete; the lists either repeated the same patterns or were truncated before the CodeQL section, causing CodeQL to always execute and resulting in only 24.5 s saved per commit. Each attempt required 10–81 minutes on free GPUs, whereas Opus required only 1–10 minutes.

Replayed over the 15 streams with P = 40 h, a profile never refreshed after its first 10 scans saved 73.7 s per commit (49.7\%) and missed 60 of the 299 commits with warnings. Refreshing on every dependency change missed fewer (36) but saved only 51.4 s because such changes are frequent and every refresh is a full scan. Profiles saved less than the per-tool LLM selectors because they decide per project rather than per change, but they need no model, no network, and no money.

\section{Discussion}

\subsection{Decide Whether to Scan, Not Which Rules }
Our results all point in the same direction. Almost half the scan time is fixed, so you can only save at most half of it by choosing rules, while you can save almost all of it by just skipping the tool. LLMs and the risk dial are comparatively better than any rule selector for per-tool decisions. Cheap selectors, such as a keyword rule, a 0.5B model on a CPU, or a per-project profile, save similar amounts of time as the best commercial model but with somewhat more misses. For tool builders, the highest single cost is the database creation (52.0\% of its time), and more than half of its query evaluation is shared work. Incremental extraction and reuse across commits, as in CodeQL's incremental pull request analysis~\cite{githubIncrementalSecurity, githubFasterIncremental}, would save more than any rule selector could. For CI maintainers, the question of whether to select comes down to what a missed vulnerability costs you: if it is below a few tens of dev hours, then a per-tool decision via a cheap selector will save you time overall. If a miss could become a security incident, then running all the rules is actually quite affordable as the scans already fit within a 10-minute budget.

\subsection{Compile, Don’t Call}
\begin{figure}[!ht]
  \centering
 \includegraphics[width=0.6\linewidth]{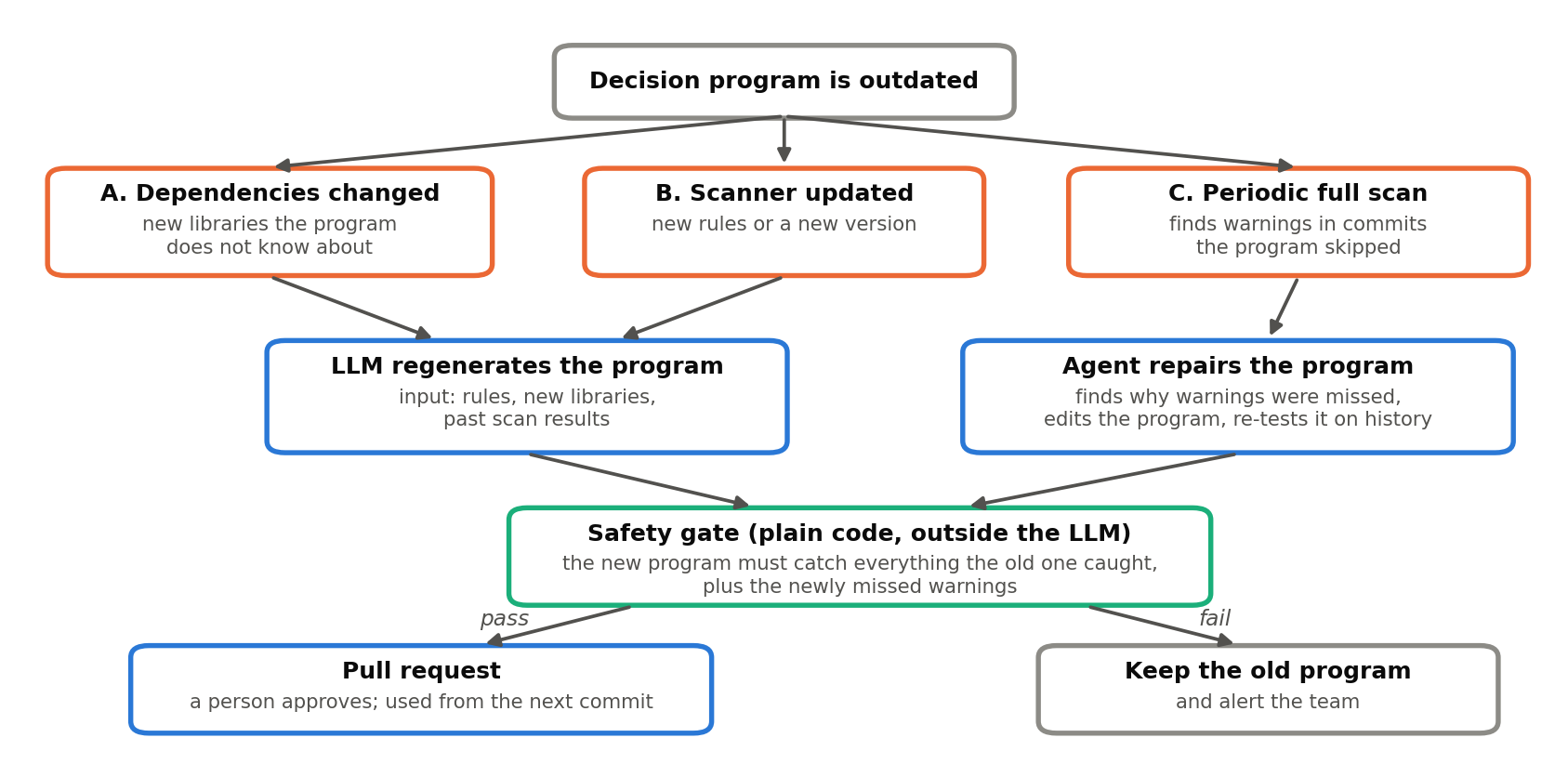}
  \caption{Proposed workflow for keeping a decision program up to date. Only the generation step was tested in this version of the study.}
  \label{fig:proposed-workflow}
  \Description{A flowchart showing how the decision program would work in the proposed approach}
\end{figure}

In line with the work on compiled AI~\cite{trooskens2026, dong2026}, the most capable model was just as useful when it wrote a small decision program once as when it was invoked on every commit, and, once written, it no longer added latency or running cost at commit time. This was true for both a decision program and a scan policy. The decision program is in effect a cache of the model's knowledge of the rules and of the past scan results, and like any cache it can become stale. Figure~\ref{fig:proposed-workflow} shows one possible way to keep it up to date; this design is proposed and has not yet been evaluated. The program is considered stale in three circumstances: the project adopts libraries that the program does not know about, the scanner's rules or version change, or a periodic full scan discovers warnings in commits that the program would have skipped. In the first two cases, the LLM regenerates the program from the rules, the new libraries, and the past scan results. In the third case, an agent works out why the warnings were missed, edits the program, and re-tests it on the project history. A safety gate outside the LLM will accept the new program only if it still catches everything the old one did, plus the new warnings it now catches, and a pull request is required for a human to approve it. If the pull request is not approved, then the old program remains, and the team is alerted. Our results are only for the step in which the LLM writes the program. Opus was able to do this reliably, whereas the open model was not yet able to do it in a single attempt and would require this repair loop.

\section{Threats to Validity and Future Work}
This is an initial study, and we had to set its scope based on the resources available to us. First, the number of vulnerabilities is small, the full rule set detected 52, of which 44 were in the 1,000-commit benchmark and 8 in the streams, so differences of a few missed vulnerabilities between selectors are not statistically significant. In addition, we identified vulnerability-contributing commits automatically, and not all have been manually verified, so the vulnerability-based numbers are preliminary; the timing results and missed warnings do not depend on them. Second, we could test only open models that fit on free GPUs, Qwen3.8-27B ran in 4-bit precision with its reasoning mode off, reflecting this setting rather than the limit of open models. Third, the study covers Java, two tools, and open-source projects, and scans whole snapshots as a full CI scan does; incremental analysis would lower the fixed cost and shift the balance between rule and tool selection. Future work will extend the study to more vulnerabilities, languages, and tools, and to larger open models with a check-and-repair loop.

\section{Conclusion}
Security scans in CI spend nearly half their time on work that is simply unremovable by any choice of rules, and the bulk of the rule time is spent on rules that find nothing. Choosing rules therefore provides little benefit, whereas deciding whether to run each tool provides most of the benefit. LLMs make a good decision per tool, but a poor decision per rule, and a capable model is just as useful when it makes the decision once as when it is called on every commit. The practical advice is therefore very simple: make the scan itself cheaper, decide per tool whether or not to scan, take the model out of the commit path and make the decision on what a missed vulnerability would cost.

\section{LLM Usage Statement}
The authors used large language model (LLM) assistants extensively in this study. They helped scrape data, generate scripts, and analyze data. The first author wrote an initial rough draft of the manuscript,
which LLM assistants substantially rewrote and expanded into the present text. The authors chose the research questions and directed the study flow. Both authors reviewed the dataset,  scripts, and final manuscript and take full responsibility for all content, numbers, and citations. LLM assistants are not authors of this paper.

\bibliographystyle{ACM-Reference-Format}
\bibliography{sast-rule-selection}

\end{document}